\documentclass[11pt]{article}
\usepackage[a4paper,margin=2.4cm]{geometry}
\usepackage{amsmath,amssymb}
\usepackage{graphicx}
\usepackage{booktabs}
\usepackage[T1]{fontenc}
\usepackage{lmodern}
\usepackage{setspace}
\usepackage[numbers,super,sort&compress]{natbib}
\usepackage[font=small,labelfont=bf]{caption}
\DeclareCaptionLabelSeparator{pipe}{\ $|$\ }
\usepackage[colorlinks,linkcolor=blue,citecolor=blue,urlcolor=blue]{hyperref}

\newcommand{\Zal}{Z\alpha}
\newcommand{\me}[1]{\langle #1\rangle}

\begin{document}

\begin{center}
{\LARGE\bfseries A half-integer power of the fine-structure constant\\[2pt] resolves the helium ionization-energy anomaly\par}
\vspace{14pt}
{\large Andrzej Czarnecki$^{1}$ \& Mariusz Puchalski$^{2}$\par}
\vspace{8pt}
{\small $^1$Department of Physics, University of Alberta, Edmonton, Alberta T6G 2E1, Canada.\\
$^2$Faculty of Chemistry, Adam Mickiewicz University, Uniwersytetu Pozna\'nskiego 8, 61-614 Pozna\'n, Poland.}
\vspace{6pt}

\end{center}

\vspace{6pt}
\noindent\textbf{%
Helium spectroscopy provides a precision test of quantum electrodynamics (QED) in the simplest atom with electron
correlation. The measured ionization energy of the $2\,^3S_1$ state  in $^4$He and $^3$He exceeds the theory by nine standard deviations. This gap has prompted proposals of new forces between electrons and of dedicated searches. Here we derive a contribution of order $m\alpha^{15/2}$ from two-photon exchange between the electrons, where $m$
is the electron mass and $\alpha$ the fine-structure constant. We test its scaling against a calculation to all
orders in $Z\alpha$ at first order in $1/Z$. In $^4$He this term and a logarithmic correction from the same region
raise the $2\,^3S_1$ ionization energy by $0.283$~MHz. Including our estimate of higher orders brings the shift to
$0.45(5)$~MHz, close to the observed discrepancy of $0.477(53)$~MHz.}

George Series advised his students, as Theodor H{\"a}nsch recalls, to ``never measure anything but hydrogen'' \cite{Haensch2006Lindau}. The simplicity of the hydrogen atom makes it  attractive for  testing QED. Yet no measurement on hydrogen can reveal an effect that requires the presence of another electron.

Helium is the simplest atom in which such effects can be studied. Although its Schr{\"o}dinger equation has no known analytical solution, its energy levels can be calculated with remarkable precision. The measured ionization energy of the metastable $2\,{}^3S_1$ state of helium  exceeds the theoretical prediction by only four parts in ten billion. This small difference amounts to nine standard deviations ($\sigma$).

The previous prediction combined a calculation through $m\alpha^7$ with a hydrogenic estimate of radiative
corrections at order $m\alpha^8$ \cite{Patkos:2021wam}. Two-photon exchange between the electrons gives a
nonradiative contribution at order $m\alpha^{15/2}$.

The helium spectrum is now measured to a few parts in $10^{13}$. Such measurements determine the difference of the squared charge radii of the helion and the alpha particle \cite{Steinebach:2026}. Helium is also used to search for new interactions \cite{Delaunay:2026ymq}. Theory expresses its energy levels as a series in the fine-structure constant $\alpha\approx1/137$ and its logarithm. In units with $\hbar=c=1$, the nonrelativistic energy is of order $m\alpha^2$. Relativistic and radiative corrections follow at orders $m\alpha^4$, $m\alpha^5$ and beyond. For helium triplet states, all terms through $m\alpha^7$ have been calculated \cite{Patkos:2020qvx,Patkos:2020enp,Patkos:2021wam}.

By extrapolating a Rydberg series, Clausen and colleagues measured the ionization energy of metastable $2\,^3S_1$ helium \cite{Clausen:2025myb}. It exceeds the prediction \cite{Patkos:2021wam} by $0.477(53)$~MHz. Their earlier measurement for the singlet $2\,^1S_0$ state, combined with the $2\,^1S$--$2\,^3S$ interval, had already placed the $2\,^3S_1$ ionization energy above the prediction \cite{Clausen:2021xyd}. Two independent calculations of the Rydberg levels confirm the measured value to within 0.02~MHz \cite{Drake:2026,Drake:2026yak,Chi:2026}. A different route avoids the Rydberg series altogether. It combines the measured $2\,^3S_1$--$8\,^3D_1$ two-photon transition with the calculated $8\,^3D_1$ energy and gives an excess of $0.42(8)$~MHz \cite{Wu:2025}. The same excess, $0.482(53)$~MHz, appears in $^3$He \cite{Clausen:2025,Cong:2026kuv}, disfavouring a nuclear origin. The $2\,^3S$--$2\,^3P$ interval agrees with theory \cite{Patkos:2021wam,Wen:2024xbe}. By contrast, the measured transitions from $2\,^3S_1$ and $2\,^3P_0$ to $3\,^3D_1$ differ from theory by 6 and 15 standard deviations \cite{Patkos:2021wam}. Thus the $2\,^3S$ and $2\,^3P$ levels appear shifted by nearly the same amount relative to $3\,^3D$. The anomaly has prompted the hypothesis of a new force between electrons \cite{Cong:2026kuv}. Positronium spectroscopy \cite{Perez-Rios:2026vbe} and highly charged ions \cite{Moretti:2026fje} have been proposed as tests of this hypothesis. A recent review instead suspects an unidentified problem in the theory. Such a problem would shift the $2\,^3S$ and $2\,^3P$ levels alike \cite{Delaunay:2026ymq}.

A separate, smaller tension appears within theory. Calculations for helium-like ions to all orders in $Z\alpha$ are most accurate at higher nuclear charge $Z$ \cite{Yerokhin:2022ebp}. When extrapolated towards low $Z$, they do not reproduce the part of the $m\alpha^7$ result that is first order in $1/Z$. The deviation has the same sign in all three states examined. Its possible connection to the helium anomaly has been noted \cite{Yerokhin:2022rgy} and estimated \cite{Duda:2026}.

In two-photon exchange, an electron near the nucleus can respond to a photon of energy of order $mZ\alpha$ at a momentum of order $m(Z\alpha)^{1/2}$. This intermediate, or semi-hard, scale produces a term proportional to $m\alpha^{15/2}$, outside the conventional integer-power expansion. We derive its coefficient in closed form and test it against a calculation of the two-photon exchange to all orders in $Z\alpha$. In helium, the new term, a logarithm from the same region and fitted higher-order terms together bring the ionization energy into agreement with measurement, in both isotopes. They shift the $2\,^3P$ levels by about four fifths as much as $2\,^3S$.

The exponent $15/2$ explains the tension within theory: the fit from
high $Z$ towards $Z=0$ failed because it relied on the
conventional expansion with only integer powers, since a fractional
power of $\alpha$ had never been encountered before in expressions for
atomic energy levels.

\paragraph{Locating the theoretical difference.}
We first revisited the published $m\alpha^7$ result at first order in $1/Z$, where its comparison with the all-order calculation is most direct. In this limit the unperturbed orbitals are hydrogenic. This allows accurate calculations without large correlated bases. Independent numerical evaluation reproduces both published coefficients. Our three parts of the $1/Z$ slope of the relativistic Bethe logarithm agree with a fit to its published values (Supplementary Section~2). We then separated the $m\alpha^7$ correction into the classes of diagrams used in the all-order calculation. The screened self-energy agrees with its all-order counterpart. The difference is concentrated in the two-photon exchange between the electrons (Supplementary Section~3). This points to a contribution that the checked $m\alpha^7$ coefficients do not contain.

\paragraph{A scale between atomic and relativistic momenta.}
Effective theories of atoms separate energy scales. We write $x=\Zal$; for helium $x=0.0146$. The electrons
move with momenta of order $mx$ and are bound by energies of order $mx^2$. Relativistic effects arise at momenta of
order $m$. The usual threshold expansion in nonrelativistic QED (NRQED) distinguishes hard, soft, potential and ultrasoft
regions \cite{Beneke:1997zp}.

\begin{figure}[htb]
\centering
\includegraphics[width=0.98\textwidth]{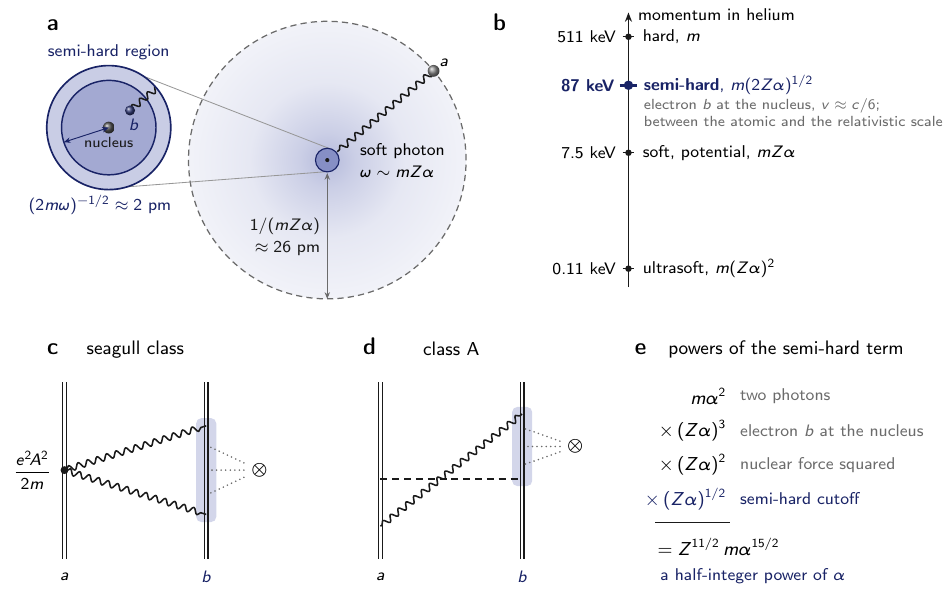}
\caption{\textbf{The semi-hard region.} \textbf{a}, While a soft photon of energy $\omega\sim mZ\alpha$ is in flight
between the electrons, electron $b$ is close to the nucleus, at a distance $(2m\omega)^{-1/2}$, about a tenth of the
radius $1/(mZ\alpha)$ of the $1s$ orbital. Distances are for helium and drawn to scale. The magnified view enlarges
the semi-hard region (blue) 4 times. \textbf{b}, The scales of momentum in helium, on a logarithmic axis. The semi-hard momentum (blue) is of the order of the geometric mean of $m$ and $mZ\alpha$. \textbf{c},~\textbf{d}, The two classes of the two-photon exchange that contain
the region. Double lines are bound electrons, dotted lines the Coulomb field of the nucleus ($\otimes$), wavy lines
transverse photons and the dashed line the Coulomb interaction of the electrons. The blue band marks electron $b$
near the nucleus, where it carries the semi-hard momentum. In \textbf{c} electron $a$ absorbs
both photons at one point, through the seagull vertex $e^2A^2/2m$. In the relativistic theory this vertex comes from
negative-energy states. In \textbf{d} one transverse photon is exchanged together with the Coulomb interaction.
\textbf{e}, The powers of the semi-hard term, read off from the mechanism (main text).}
\label{fig:regions}
\end{figure}

Consider a photon exchanged between the two electrons (Fig.~\ref{fig:regions}a). It carries a momentum of order
$mx$, the inverse distance between them. Its energy can be of the same order, $mx$; such a photon is called soft.
While it is in flight, the atom is off its energy shell by about $mx$. The expansion in the ratio of excitation energy to photon energy $\omega$ is non-uniform. Near the nucleus,
intermediate states with $p\sim\sqrt{2m\omega}$ have kinetic energies comparable to $\omega$. We call this
momentum scale semi-hard (Fig.~\ref{fig:regions}b). In helium the corresponding distance is about 2~pm.

One electron probes the nuclear Coulomb field at short distances. The other, at an atomic distance, sets the photon energy scale $\omega\sim mx$. The exchange considered here requires two electrons in a nuclear field. Spectroscopy of hydrogen or positronium
therefore cannot test this particular contribution. A region of this kind, with momenta of
order $(m\omega)^{1/2}$, does appear in the decay of orthopositronium into three photons when one photon is soft
\cite{RuizFemenia:2007qx}. There the decay kinematics fixes the photon energy.

\paragraph{A non-analytic contribution.}
Two classes of the two-photon exchange contain the semi-hard region (Fig.~\ref{fig:regions}c,d). In both, electron
$b$ is near the nucleus and responds to the photon through its velocity. Its response function is
$R_b(w)=\me{b|\mathbf p\,(\epsilon_b-w-h)^{-1}\mathbf p|b}$, where $h$ is the hydrogenic Hamiltonian and $w$ the
photon energy in units of $mx^2$. At large $w$,
\begin{equation}
R_b(w)=-\frac{\me{p^2}}{w}+\frac{2\pi\psi_b^2}{w^2}-\frac{4\sqrt2\,\pi\psi_b^2}{w^{5/2}}
+\frac{4\pi\psi_b^2\ln w}{w^3}+\dots,
\label{eq:tail}
\end{equation}
where $\psi_b$ is the wave function at the nucleus. This expansion is known from calculations of the Bethe
logarithm \cite{Korobov:2012}. The published
derivation of the $m\alpha^7$ correction expands the energy denominators in this way, to first order for the
seagull vertex and to third order for a single transverse photon \cite{Patkos:2020qvx}. These steps are exact at
order $m\alpha^7$.

The next spectral moment diverges at the nuclear Coulomb singularity. Summing over the spectrum before expanding
gives the $w^{-5/2}$ term (Methods). Retardation couples this response to the distance of the second electron,
giving a term of order $m\alpha^{15/2}$ (Supplementary Section~10).

Inserting the response into the exchange and integrating over the photon energy gives the energy in closed form
(Methods). The term of order $m\alpha^{15/2}$ is, in atomic units,
\begin{equation}
E_{\rm sh}=-\frac{3392\sqrt{2\pi}}{693}\,Z^2\alpha^{11/2}
\Big\langle\delta^3(\mathbf r_1)\,r_2^{-1/2}+\delta^3(\mathbf r_2)\,r_1^{-1/2}\Big\rangle\,E_h,
\label{eq:Esh}
\end{equation}
with $E_h=m\alpha^2$. The operator measures the probability that one electron is at the nucleus, weighted by the
inverse square root of the distance of the other electron. The powers can be read off from the mechanism. The density of electron
$b$ at the nucleus gives $(Z\alpha)^3$, and the two photons give $\alpha^2$. The square of the nuclear force, $(Z\alpha)^2/r^4$, enters the $w^{-5/2}$ term. The electron propagator regulates
the short-distance integral on the scale $(2m\omega)^{-1/2}$, leaving a factor $(2m\omega)^{1/2}$ (Supplementary
Section~6). The other
electron sets the scale of $\omega$ at $mZ\alpha$, so this factor is of order $m(Z\alpha)^{1/2}$, and it carries the $r_2^{-1/2}$ of the
operator. Together these factors give $m\alpha^2(Z\alpha)^{11/2}$, a term of order $m\alpha^{15/2}$ (Fig.~\ref{fig:regions}e). The same region also gives a logarithm at the next
order,
\begin{equation}
E_{\rm log}=\frac{8\pi}{9}\,Z^3\alpha^6\ln(Z\alpha)^{-2}\,\me{\delta^3(\mathbf r_1)+\delta^3(\mathbf r_2)}\,E_h .
\label{eq:Elog}
\end{equation}
At order $m\alpha^7$ the same two classes give a logarithm proportional to
$\me{\delta^3(\mathbf r_1)r_2^{-1}+\delta^3(\mathbf r_2)r_1^{-1}}$. Its coefficient equals the one in the
published $m\alpha^7$ correction \cite{Patkos:2021wam}. This checks the normalization and the sign of
Eqs.~(\ref{eq:Esh}) and (\ref{eq:Elog}) (Methods).
For the hydrogenic $1s2s\,^3S$ state, Eq.~(\ref{eq:Esh}) reads $c_{55}Z^{11/2}m\alpha^{15/2}$ with
$c_{55}=-1.929$. For $1s2p\,^3P$, $c_{55}=-1.893$. Both levels thus move by nearly the same amount, as the data
require.

\paragraph{A test to all orders in $\Zal$.}
To test Eqs.~(\ref{eq:Esh}) and (\ref{eq:Elog}), we computed the two-photon exchange between the electrons exactly in
$x$, at first order in $1/Z$. The calculation uses the Dirac equation with its negative-energy states and retarded
photons. It retains $Z\alpha$ to all orders at this order in the interelectronic interaction (Methods). It reproduces
the published all-order results for $Z=10$ to 40 \cite{Yerokhin:2022ebp}. It also reproduces the coefficients of the
orders $x^3$ and $x^4$ that follow from the published theory. An integration contour in the complex plane of the photon
energy let us carry the calculation down to $x=0.00125$, or $Z=0.17$. The class with two transverse photons reaches
$x=0.0006$, or $Z=0.08$. Helium, at $x=0.0146$, lies well inside the computed range.

\begin{figure}[htb]
\centering
\includegraphics[width=0.90\textwidth]{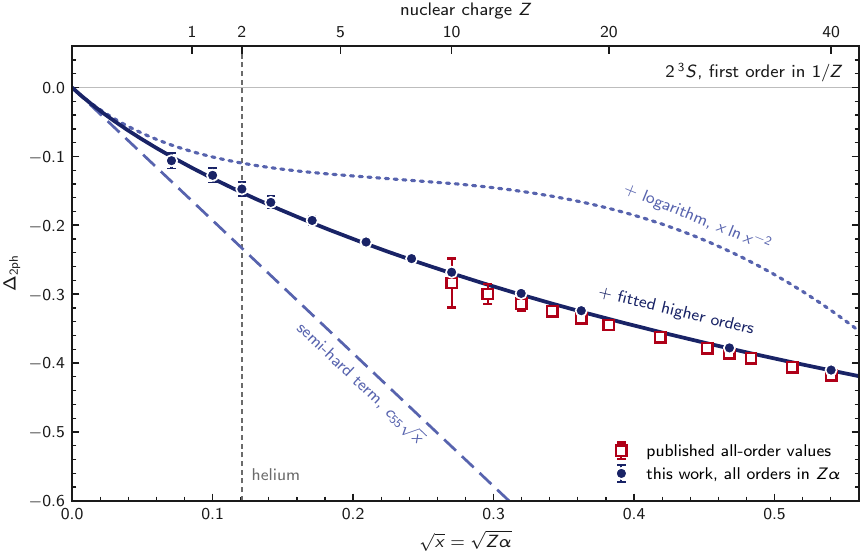}
\caption{\textbf{The half-integer power in the exact two-photon
    exchange.} The quantity $\Delta_{\rm 2ph}$ is the two-photon
  exchange of $2\,^3S$, at first order in $1/Z$ and in units of
  $m\alpha^2$, minus its terms of order $x^3$, $x^4$ and NRQED's term
  of order $x^5$, all divided by $x^5$; $x=Z\alpha$. Circles: the
  transverse--transverse and Coulomb--transverse contributions of this
  work, computed to all orders in $x$. The error bars show half the
  range over radial bases and fits, with a minimum of 0.001. Squares:
  the published all-order values, with their reported uncertainties
  \cite{Yerokhin:2022ebp}. Dashed line: the semi-hard term,
  $c_{55}\sqrt x$, from Eq.~(\ref{eq:Esh}).  Dotted line: plus the
  logarithm of Eq.~(\ref{eq:Elog}). Solid line: plus fitted terms of
  orders $x^6$, $x^{13/2}$, $x^7$ and $x^7\ln x$. Plotted against
  $\sqrt x$, the semi-hard term is a straight line through the
  origin. A series in integer powers of $x$, even with logarithms,
  would reach the origin with zero slope.}
\label{fig:data}
\end{figure}

Figure~\ref{fig:data} shows the exchange minus its fitted $x^3$ and $x^4$ terms and NRQED's $x^5$ term, divided by
$x^5$. 
A series in integer powers of $x$, even with logarithms, would reach the origin with zero slope.
 The computed residual is instead consistent with the predicted leading term, $c_{55}\sqrt x$. The published
all-order values follow the same curve at larger $x$. Two fits make this quantitative (Supplementary Table~3). First,
we fix NRQED's $x^5$ term and leave the power of the new term free. For all but one form of the higher-order terms,
the fitted power lies between 5.47 and 5.56, which brackets $11/2$. The integer powers 5 and 6 fit worse, with
residuals at least three times larger. Second, we fix $c_{55}$ at its predicted value. The fit then returns NRQED's
two coefficients of order $x^5$ within a few per cent. Without the new term, the fitted constant falls short of
NRQED's by a factor of 2.6. Supplementary Section~5 adds three tests: the seagull class alone, the published
all-order values alone and the prediction of a withheld helium point.

With the $x^5$ terms fixed and $b_{81}$ free, including the predicted term reduces the median error at the
withheld helium point from 2.1 to 0.5~kHz. If the entire $x^5$ contribution is fitted, the data do not determine
the exponent (Supplementary Section~5).

\begin{figure}[htb]
\centering
\includegraphics[width=0.99\textwidth]{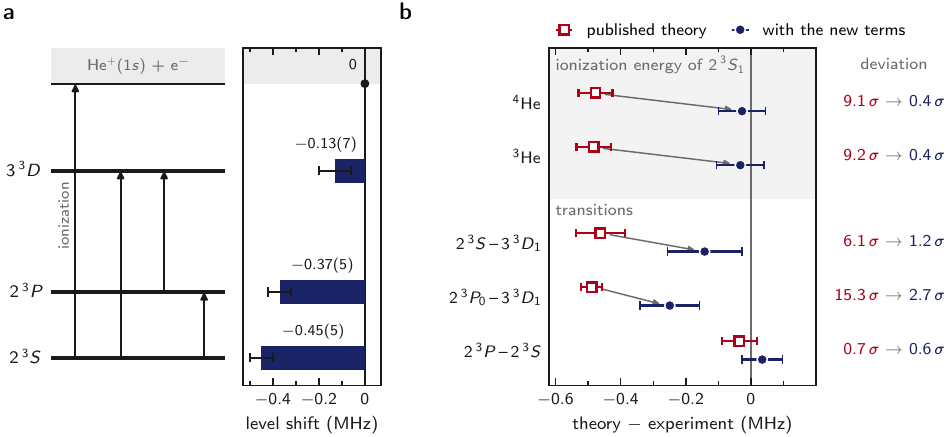}
\caption{\textbf{Theory against experiment for helium.} \textbf{a},
  The triplet levels, drawn to scale, and the measured intervals
  (arrows). Bars: the shifts computed here, from the two-photon
  exchange beyond the published theory (for $3\,^3D$, all of it beyond
  $m\alpha^6$). They hold for both isotopes. He$^+$ has a single
  electron, so the ionization limit does not move. \textbf{b}, Theory
  minus experiment for the ionization energy of $2\,^3S_1$ in $^4$He
  \cite{Clausen:2025myb} and $^3$He \cite{Clausen:2025}, and for three
  transitions. Squares: the published theory \cite{Patkos:2021wam}
  (for $^3$He, as compiled in ref.~\cite{Cong:2026kuv}). Circles: with
  the shifts of \textbf{a}. The lines to $3\,^3D_1$ are as compiled in
  ref.~\cite{Patkos:2021wam}. Their uncertainties omit the $\pm23$~kHz
  of the $3\,^3D_1$ theory (Supplementary Section~8). The
  $2\,^3P$--$2\,^3S$ centroid uses the most recent measurement
  \cite{Wen:2024xbe}. Its shift of $+0.07(3)$~MHz comes from fits
  matched between the two levels (Supplementary Section~7). The uncertainties of the shifts are added in quadrature.}
\label{fig:levels}
\end{figure}

\paragraph{Helium.}
In helium the electrons are correlated, and the first order in $1/Z$ is not accurate enough. The two operators probe one electron at the nucleus and the other at atomic distances.
At the nucleus, the cusp condition relates the radial derivative of the spherically averaged wave function
to its value there. We evaluate Eqs.~(\ref{eq:Esh}) and (\ref{eq:Elog}) with correlated helium wave functions
(Supplementary Sections~6 and 10). Our variational calculation in a Hylleraas basis
reproduces the published energies \cite{Patkos:2016} and the published electron densities at the nucleus
\cite{Yerokhin:2018}. Correlation reduces the semi-hard term to 0.77 of its first-order value for $2\,^3S$.
Table~\ref{tab:helium} gives the budget.
Its exact first-order values come from a second, independent code. The two codes agree class by class, and the
second carries the partial waves further (Methods). Beyond NRQED's $m\alpha^7$ term, the
two-photon exchange lowers the $2\,^3S$ level by $0.45(5)$~MHz. The $0.05$~MHz half-width reflects the fits and screening factors in Supplementary Section~6. Some alternative
screening models give shifts outside the ranges in Fig.~\ref{fig:levels} (Supplementary Section~11).

\begin{table}[t]
\centering
\caption{\textbf{The $2\,^3S$ level of helium.} The two-photon exchange beyond NRQED's $m\alpha^7$ term, in MHz.
Screened values use correlated wave functions for Eqs.~(\ref{eq:Esh}) and (\ref{eq:Elog}). The higher orders include the small Coulomb--Coulomb class and are
screened by a factor between 0.75 and 1. The uncertainty of the first-order total is the spread of the fits.}
\label{tab:helium}
\begin{tabular}{lrr}
\toprule
term & first order in $1/Z$ & screened \\
\midrule
semi-hard, Eq.~(\ref{eq:Esh}) & $-1.016$ & $-0.778$ \\
logarithm, Eq.~(\ref{eq:Elog}) & $+0.538$ & $+0.496$ \\
higher orders, fitted & $-0.198$ & $-0.164$ \\
\midrule
total & $-0.68(1)$ & $-0.45(5)$ \\
required shift: experiment minus theory \cite{Clausen:2025myb} & & $-0.477(53)$ \\
\bottomrule
\end{tabular}
\end{table}
\begingroup\clubpenalty=10000

For $^4$He the predicted $2\,^3S_1$ ionization energy rises to $1\,152\,842\,742.68(7)$~MHz.
Using the rounded shift in Fig.~\ref{fig:levels}a, theory lies 27~kHz below the measured value
\cite{Clausen:2025myb}. The result also agrees with the $8\,^3D_1$ determination,
$1\,152\,842\,742.652(54)$~MHz \cite{Wu:2025}. The new terms are independent of nuclear structure,
and finite nuclear mass changes them by a relative amount of order $10^{-4}$. Applying the same
shift to $^3$He leaves theory 32~kHz below experiment \cite{Clausen:2025,Cong:2026kuv}
(Fig.~\ref{fig:levels}b).\par
\endgroup

For $2\,^3P$ we use the centroid of the three fine-structure levels.
There the dependence of NRQED's $x^5$ term on $J$ averages out, and the rest of that term follows from the published
operators. Equations (\ref{eq:Esh}) and (\ref{eq:Elog}) shift all $2\,^3P_J$ levels equally. Assuming the same for the fitted
remainder, we use the centroid shift of $-0.37(5)$~MHz for $2\,^3P_0$. At 1083~nm the rounded shift of
$+0.07(3)$~MHz from matched fits changes theory minus experiment \cite{Wen:2024xbe} from $-35$ to $+35$~kHz. For $3\,^3D$ the published theory is complete only through order
$m\alpha^6$ \cite{Wienczek:2019vup,Yerokhin:2020kni}. All of its two-photon exchange beyond $m\alpha^6$ is therefore new. We computed it
exactly at first order in $1/Z$ and screened it with a model (Methods). It lowers the $3\,^3D$ level by only
$0.13(7)$~MHz, because the $3d$ electron stays far from the nucleus and sees a screened charge. With a correlated
$3\,^3D$ wave function in place of the screened $3d$ orbital, this value changes by less than 1~kHz. The uncertainty
covers the approximations that the model makes for the inner $1s$ electron. The predicted transition frequencies from $2\,^3S_1$ and $2\,^3P_0$ to $3\,^3D_1$ then lie 142 and 249~kHz below
the measured values, respectively (Fig.~\ref{fig:levels}b).

Photon recoil may account for most of the discrepancy in the 588~nm line from $2\,^3P_0$. That line
was measured by a form of saturation
spectroscopy \cite{Luo:2016}.  Recoil splits a resonance
into two components, $\nu_r=h\nu^2/(2Mc^2)=144$~kHz above and below
the transition frequency. They balance only if the two levels decay
equally fast. Here the hole burned in the longer-lived $2\,^3P_0$
level outweighs the population of the shorter-lived $3\,^3D_1$
level. Atoms that decay back to $2\,^3P_0$ enhance the imbalance. After extrapolation to zero power and pressure, our model predicts a line centre 0.16 to 0.22~MHz above the
transition frequency (Supplementary Section~8). The published correction budget
lists no recoil term \cite{Luo:2016}. Its authors confirm that no
recoil correction was applied (L.-B. Wang, private communication). Figure~\ref{fig:levels}b uses the published frequency. Subtracting the modelled shift would bring the residual
from $-249$ to between $-89$ and $-29$~kHz. For the $3\,^1D_2$--$3\,^3D_1$ interval inferred from this line and
three others, including the 1083~nm line \cite{Wen:2024xbe}, experiment minus theory \cite{Yerokhin:2020kni} would
change from $-142(39)$ to between $+18$ and $+78$~kHz (Supplementary Section~8). A two-photon exchange computed with correlated $3\,^3D$ states
would test our $3\,^3D$ shift further.

The singlet $2\,^1S$ level does not yet offer a sharp test. Its $m\alpha^7$ correction has only been estimated from
hydrogen, with an uncertainty of 0.7~MHz in the $2\,^1S$--$2\,^3S$ interval \cite{Patkos:2016iuw}. That interval is
measured to 48~Hz \cite{Steinebach:2026}. Correlation reduces the semi-hard operator of
$2\,^1S$ to 0.57 of its first-order value, against 0.77 for $2\,^3S$. The shifts from Eqs.~(\ref{eq:Esh}) and (\ref{eq:Elog}) together differ by about 2~kHz between the two states
(Supplementary Section~9).

\paragraph{Outlook.}
The semi-hard contribution shows how a short-distance region can alter the expansion of a precision bound-state
calculation. In helium the two analytic terms account for about 60\% of the ionization-energy discrepancy. Including our
estimate of higher orders brings both isotopes into agreement with experiment.
The residual discrepancies of the lines to $3\,^3D_1$ and the approximate treatment of screening motivate
a calculation of the two-photon exchange in correlated helium.

Molecular hydrogen offers a test of whether the same mechanism contributes in molecules \cite{Doran:2026}.
A comparison with the singlet levels of helium awaits a complete calculation of their $m\alpha^7$ correction.
Helium spectroscopy can constrain new electron--electron interactions with mediators lighter than
about 1~keV \cite{Delaunay:2026ymq}. Bounds inferred
from the anomaly itself \cite{Cong:2026kuv} should be reassessed with the new contribution.

\section*{Methods}

\paragraph{Expansions and units.}
We use $x=\Zal$ and Z-scaled atomic units: lengths in $1/(m\Zal)$ and energies in $m(\Zal)^2$. At first order in
$1/Z$ the two-photon exchange between the electrons, in units of $m\alpha^2$, is a function $F(x)$. The conventional integer-power form through $x^5$ is
\begin{equation}
F=A_3x^3+A_4x^4+x^5\big(b_{71}L+b_{70}\big)+\cdots,\qquad L=\ln x^{-2}.
\label{eq:Fseries}
\end{equation}
The ellipsis includes the $x^{11/2}$ contribution identified here. A term $c\,x^n$ of $F$ is $c\,Z^n m\alpha^{n+2}$ in
ordinary units. One unit of $m\alpha^7$ is $0.136\,154$~MHz, so a term $c\,x^5$ is $4.357\,c$~MHz at $Z=2$. We
obtained $b_{71}=-0.0709$ and $b_{70}=0.5440$ by splitting the published $m\alpha^7$ correction \cite{Patkos:2021wam}
into classes of diagrams (Supplementary Section~3).

\paragraph{The response near the nucleus.}
The expansion of $R_b(w)$ in $1/w$ produces the moments $\me{\mathbf p\,(h-\epsilon_b)^n\,\mathbf p}$. The moment
with $n=0$ gives $\me{p^2}$. The moment with $n=1$ is $\frac12\me{\nabla^2V}=2\pi\psi_b^2$ for the Coulomb potential
$V=-1/r$. The moment with $n=2$ is $\me{(\nabla V)^2}$, which diverges at the nucleus. The divergence comes from
distances $r\sim w^{-1/2}$. There the kinetic energy equals $w$, and the Coulomb potential is a small perturbation of
free motion. The free motion gives the term $-4\sqrt2\,\pi\psi_b^2w^{-5/2}$ of Eq.~(\ref{eq:tail}), and the first
Coulomb correction the term $4\pi\psi_b^2w^{-3}\ln w$. We checked both against exact sums over the Coulomb--Sturmian
spectrum, for $w$ up to $10^5$, for the $1s$ and $2s$ states and for the $1s$--$2s$ cross term. The coefficient of the
half-integer power agrees to $3\times10^{-5}$ for $1s$, $4\times10^{-4}$ for $2s$ and about 1\% for the cross term. The
coefficient of the logarithm agrees to 0.5\% for $1s$ and 3\% for $2s$. An expansion in integer powers
of $1/w$ cannot produce the half-integer term. It appears only when the region near the nucleus is treated
separately.

\paragraph{The seagull class in closed form.}
In Fig.~\ref{fig:regions}c, electron $a$ absorbs both photons at one point. We sum the three time orderings of the
seagull vertex relative to the two vertices of electron $b$, and we rotate the photon energy to the imaginary axis.
The two photon propagators then factorize. The energy is
\begin{equation}
F=-\frac{x^3}{4\pi}\int_0^\infty du\,\mathrm{Re}\,R_b(iu/x)\,\left\langle\frac{q(ur)}{r^2}\right\rangle_a ,
\label{eq:F}
\end{equation}
plus the terms with $a\leftrightarrow b$ and the exchange terms. Here
$q(t)=\frac83e^{-2t}-\frac{16}3e^{-t}g+8g^2$, with $g(t)=[1-e^{-t}(1+t)]/t^2$. It is the contraction of two
transverse Yukawa propagators from the nucleus to electron $a$. The variable $r$ is the distance of electron $a$ from
the nucleus. The leading term of $R_b$, $-\me{p^2}/w$, has no real part on the imaginary axis. Its contribution comes from
$u\lesssim x$, where the excitation energies of electron $b$ enter. For positive excitation energies,
$\int_0^\infty du\,\mathrm{Re}\,R_b(iu/x)=-\frac\pi2\,x\me{p^2}$. With $q(0)=2$, Eq.~(\ref{eq:F}) then gives the
static seagull term with the Breit vector potential, which fixes the normalization.
 A term $Aw^s$ of $R_b$ gives
\begin{equation}
F_s=-\frac{A}{4\pi}\cos\frac{\pi s}{2}\,x^{3-s}\,M(s)\,\me{r^{-s-3}}_a ,\qquad M(s)=\int_0^\infty t^s q(t)\,dt ,
\label{eq:Fs}
\end{equation}
with $M(s)$ continued analytically in $s$. The term $w^{-5/2}$ gives the order $x^{11/2}$, with
$M(-\tfrac52)=\frac{64\sqrt\pi}{693}(53\sqrt2-4)$. The same value follows without continuation from the convergent
integral of $[q(t)-2+32t/9]\,t^{-5/2}$, where the first two terms of $q$ at small $t$ are subtracted
(Supplementary Section~5). Summed over both electrons and the exchange, the weights combine
into $\Sigma=\me{\delta^3(\mathbf r_1)r_2^{-1/2}+\delta^3(\mathbf r_2)r_1^{-1/2}}$, evaluated with hydrogenic
orbitals in Z-scaled units. The seagull class gives $-M(-\tfrac52)\,\Sigma$. We tested the analytic continuation on a
model response, $R=(1+w)^{-5/2}$, for which the integral of Eq.~(\ref{eq:F}) is known by quadrature. The coefficients
of $x^{5/2}$ in the integral of Eq.~(\ref{eq:F}), without its prefactor $x^3$, agree to $3\times10^{-6}$.

Two more coefficients follow from the same formula. At $s=-2$, $M(s)$ has a pole. The pole yields a logarithm at
order $x^5$, $b_{71}^{\rm seagull}=-\frac89\me{\delta^3(\mathbf r_1)r_2^{-1}+\delta^3(\mathbf r_2)r_1^{-1}}$. For
$2\,^3S$ it is $-49/(243\pi)$. At $s=-3$, the logarithm of $R_b$ in Eq.~(\ref{eq:tail}) gives the logarithm of order
$x^6$, $\frac{31\pi}{36}\me{\delta^3(\mathbf r_1)+\delta^3(\mathbf r_2)}\,x^6L$.

\paragraph{Class A.}
In Fig.~\ref{fig:regions}d one transverse photon is exchanged, and the
Coulomb interaction of the electrons acts during or before its
flight. Near the nucleus only the dipole term of the Coulomb
interaction moves electron~$b$. An exact partial-fraction identity
then combines the time orderings, and the same response function
appears. The class gives $-\frac{256\sqrt\pi}{693}\Sigma$ at order
$x^{11/2}$ and
$\frac{\pi}{36}\me{\delta^3(\mathbf r_1)+\delta^3(\mathbf r_2)}$ at
order $x^6L$. We checked both against this class computed exactly in
$x$ for nonrelativistic electrons, with one retarded photon and the
Coulomb interaction to first order. In the sum, class A cancels the
term $-4$ of $M(-\frac52)$. This leaves Eq.~(\ref{eq:Esh}):
$c_{55}=-\frac{3392\sqrt{2\pi}}{693}\Sigma$ in Z-scaled units. The
logarithms add up to Eq.~(\ref{eq:Elog}), with
$b_{81}=\frac{8\pi}{9}\me{\delta^3(\mathbf r_1)+\delta^3(\mathbf
  r_2)}$, which is 1 for $2\,^3S$ and $8/9$ for $2\,^3P$.  The
logarithms of order $x^5$ add up in the same way. With
$\Sigma_1=\me{\delta^3(\mathbf r_1)r_2^{-1}+\delta^3(\mathbf
  r_2)r_1^{-1}}$, the seagull class gives $-\frac89\Sigma_1$ and class
A $-\frac4{45}\Sigma_1$. With $Q_3=4\pi\me{\delta^3(\mathbf r_1)/r_2}$
in atomic units, the sum, $-\frac{44}{45}\Sigma_1x^5L$, is the term
$-\frac{22}{45\pi}ZQ_3\ln\alpha^{-2}$ of the published $m\alpha^7$
exchange energy \cite{Patkos:2021wam}. The three coefficients, of
$x^5L$, $x^{11/2}$ and $x^6L$, are moments of one positive weight
function (Supplementary Section~10).

\paragraph{The two-photon exchange to all orders in $\Zal$.}
We computed the exchange in Coulomb gauge, at first order in $1/Z$, with the $1s$ and $2s$ (or $2p$) electrons in
Dirac--Coulomb orbitals. The intermediate states are the Dirac spectrum on a B-spline basis, negative-energy states
included, with 40 or 60 splines and the innermost knot at $10^{-4}$ or $10^{-5}$ in Z-scaled units. Partial waves run
up to $L=4$ or 6. The photons are retarded. The integral over the photon energy runs along a contour rotated into the
complex plane, where each photon is a radial Green function in coordinate space that decays exponentially. Bound
intermediate states with principal quantum number $n\le2$ have poles near the rotation point; their terms are
computed on a grid of photon momenta instead. A branch cut crossed by the rotation is added as a real-photon term.
The tests are listed in Supplementary Table~2. The code reproduces the published all-order values of the
two-photon exchange for $Z=10$ to 40 \cite{Yerokhin:2022ebp} within their errors, the second-order energy, and the
coefficients of $x^3$ and $x^4$.
We also computed the same exchange with an independent code. It treats $2\,^3P$ in $LS$ coupling with $J=0$, 1 and 2,
at 17 values of $x$ from 0.004 to 0.146, in radial bases of 44 and 60 panels, with partial waves up to $\ell=24$.
At the same cut the two codes agree for $2\,^3S$ within 1~kHz in the classes with a transverse photon. Its
Coulomb--Coulomb class is smoother at small $x$ than that of the first code and has no term of order $x^5$. The helium values of
Table~\ref{tab:helium} and of $2\,^3P$ use its finer basis with $\ell\le24$ (Supplementary Sections~6 and 7).
Both codes cut the partial waves at $\max(\ell_1,\ell_2)\le L$. For $2\,^3P$ this cut keeps the last block of the
crossed exchange, with $\ell_1=\ell_2=L$, while half of its partner lies outside. We therefore use the partial sum
$F_L-X_L/2$, where $X_L$ is that block. It has the same limit (Supplementary Section~7).

\paragraph{Fits.}
We fit $F/x^3$ at 16 values of $x$ between 0.00125 and 0.29, or at 12 values up to 0.073. 
Figure~\ref{fig:data} leaves out the four smallest values of $x$, below $Z=0.5$. Their error bars exceed 0.05.
The coefficients $A_3$ and
$A_4$ are free; $A_3$ absorbs a small basis error of the term with two negative-energy states. NRQED's $x^5$ term,
$c_{55}$ and $b_{81}$ are fixed, and three or four higher terms are fitted from the set $x^6$, $x^{13/2}$, $x^7$,
$x^7L$ and $x^{15/2}$. We use three radial bases and two ranges of $x$, and we vary $b_{81}$ by 30\%, since the data
test it only loosely. All fits within a factor of 3 of the best residual enter, and their spread gives the
error. For Table~\ref{tab:helium} we use the second code and the fits described in Supplementary Section~6.
In the matched fits of Supplementary Section~7 we add the same $\eta=-0.3,0,0.3$ to $b_{81}$ for
$2\,^3S$ and $2\,^3P$.

\paragraph{Helium wave functions.}
We evaluate Eqs.~(\ref{eq:Esh}) and (\ref{eq:Elog}) with correlated variational wave functions. Supplementary
Sections~6 and 10 give the short-distance argument for the leading term and specify the scope of the check at
fixed $Z$. The wave functions are expanded in an antisymmetrized
Hylleraas basis with two exponents and computed with exact rational matrix elements. The basis reproduces the
published energy of $2\,^3S$ \cite{Patkos:2016} to $5\times10^{-11}E_h$ and the published
$\me{\delta^3(\mathbf r_1)+\delta^3(\mathbf r_2)}$ \cite{Yerokhin:2018} to one part in $10^7$. We find
$\me{\delta^3(\mathbf r_1)r_2^{-1/2}+\delta^3(\mathbf r_2)r_1^{-1/2}}=1.36364$ for $2\,^3S$ and $1.27655$ for
$2\,^3P$, in atomic units. These are 0.766 and 0.731 of their values with hydrogenic orbitals. For the remaining
terms, of order $x^6$ and higher, we assume a screening factor between 0.75 and 1 and include this range in the
error.

\paragraph{The other levels.}
For $2\,^3P$  the first code runs with any reference state in $jj$ coupling; the energy is independent of the magnetic
quantum number to $10^{-14}$. It gives $2\,^3P_0$ and $2\,^3P_2$, but not the centroid, since $2\,^3P_1$ mixes with
$2\,^1P_1$. For a single level the $J$-dependent part of NRQED's $x^5$ term is not available, and fitting it does
not remove it: $2\,^3P_2$ moves by $-0.40(6)$~MHz with only the logarithm fixed.  The second code gives the centroid,
whose $x^5$ term is fixed (Supplementary Section~7). We assign its shift of $-0.37(5)$~MHz to $2\,^3P_0$ for the 588~nm comparison, assuming a common shift from the
fitted higher orders. For $3\,^3D$ we use the state
$(1s\,3d_{5/2})_{J=3}$, which has no partner of the same $J$ and parity; the new terms do not depend on $J$ at
leading order. The $3d$ electron sees a nuclear charge close to 1. We include this screening with the model of
Eq.~(\ref{eq:F}), which reproduces our exact seagull class of $3\,^3D$ within 1\% (Supplementary Section~8). The model agrees with the
variational screening of $2\,^3S$ and $2\,^3P$ within 10\%. Correlated $3\,^3D$ wave functions in place of the
screened hydrogenic $3d$ orbital change the screening factor of the order-$x^5$ constant from 0.5752 to 0.5764. The
seagull class then changes by 0.4~kHz. This check keeps the model's point-dipole coupling of the $1s$ electron at
the nucleus and its hydrogenic response. For these approximations we allow a change of 10\% in the screening of the
constant, as for $2\,^3S$ and $2\,^3P$. It moves the $3\,^3D$ level by 0.07~MHz, which we take as its uncertainty. For
$^3$He we use the shifts of $^4$He. They differ by corrections of relative order $m/M\approx10^{-4}$, a fraction of a
kilohertz.

\paragraph{Use of artificial intelligence.}
The derivations, the computer codes and the numerical calculations of
this work were carried out with the assistance of the large language
model Claude (Anthropic).  The first draft of this manuscript
was prepared with the same assistance. OpenAI Codex assisted with analytical and numerical cross-checks and with editing the manuscript and Supplementary Information.

\paragraph{Data availability.}
Selected numerical results and tests are given in the Supplementary Information. The data underlying the figures and calculations are available on request.

\paragraph{Code availability.}
The custom code needed to reproduce the main numerical
results is available  upon
reasonable request.

\paragraph{Acknowledgements.}
This work was supported by the Natural Sciences and Engineering Research Council of Canada \mbox{(NSERC)}
and the National Science Centre, Poland (Grant No.~2019/34/E/ST4/00451). We gratefully acknowledge computational resources provided by
the Polish PLGrid infrastructure (Lem at WCSS and Helios at Cyfronet) under grants PLG/2026/020320, PLG/2026/020239,
and PLG/2026/020306, the Pozna\'n Supercomputing and Networking Center (PCSS) through a computing grant, as well as Calcul
Qu\'ebec and the Digital Research Alliance of Canada.

\paragraph{Author contributions.}
A.C. and M.P.~conceived the project, carried out calculations, analysed the results, and wrote the paper and Supplementary Information.

\paragraph{Competing interests.}
The authors declare no competing interests.

\paragraph{Correspondence} and requests for materials may be sent to A.C. (andrzejc@ualberta.ca) or M.P. (mariusz.puchalski@amu.edu.pl).

\end{document}